\documentclass{optica-article}

\journal{opticajournal} % for journals or Optica Open

\articletype{Research Article}

\begin{document}

\title{Edge-native universal neural holography without carrier gratings}

\author{Yunru Gao,\authormark{1,2,\dag}, Shuo Wang,\authormark{3,4,6,\dag}, Yuxiang Sun\authormark{3,4},  Hui Wang\authormark{3,4}, Jingtian Hu\authormark{3,4}, Ruxue Wang\authormark{2}, and Nanxing Chen\authormark{3,4,5,6,*}}

\address{\authormark{1}School of Microelectronics, Shanghai University, Shanghai 200444, P. R. China\\
\authormark{2}National Key Laboratory of Materials for Integrated Circuits, Shanghai Institute of Microsystem and Information Technology, Chinese Academy of Sciences, Shanghai 200050, P. R. China\\
\authormark{3}Ministry of Industry and Information Technology Key Lab of Micro-Nano Optoelectronic Information System, Harbin Institute of Technology (Shenzhen), Shenzhen 518055, Guangdong, P. R. China\\
\authormark{4}Guangdong Provincial Key Laboratory of Semiconductor Optoelectronic Materials and Intelligent Photonic Systems, Harbin Institute of Technology (Shenzhen), Shenzhen 518055, Guangdong, P. R. China\\
\authormark{5}National Key Laboratory of Laser Spatial Information, School of Astronautics, Harbin Institute of Technology, Harbin 150001, Heilongjiang, P. R. China\\
\authormark{6}Photonic Intelligence Ltd., Shenzhen 518055, Guangdong, P. R. China
}

\email{\authormark{*}chennanxing\_hit@163.com} %% email address is required; see note below about the corresponding author designation

% use {asbstract*} to suppress the copyright line. Copyright information will be added in production

\begin{abstract*} 
Real-time neural holography holds promise for next-generation augmented and virtual reality by reconstructing light fields with accurate wavefronts. However, existing methods often introduce structured high-frequency phase artefacts and rely on carrier gratings and spatial filtering to improve reconstruction quality, sacrificing optical efficiency and increasing system complexity. Here, we present Holo-former, a lightweight and universal neural--physical framework for efficient phase-only holography at the edge, without carrier gratings or spatial filtering. Holo-former combines hierarchical Transformer representations with few-step physics-guided projections, learning a global wavefront prior to regularize the underdetermined inverse wave-propagation problem while substantially reducing model complexity and suppressing periodic phase artefacts. The system requires only 0.87 M parameters and 4.95 GMACs, while achieving an SSIM of 0.9286 and an LPIPS of 0.1477. When deployed on an NVIDIA Jetson edge platform, the complete pipeline operates at $\sim$12 frames s$^{-1}$, enabling real-time acquisition and holographic reconstruction of dynamic scenes. Overall, Holo-former provides a compact route towards universal, efficient, and edge-native holographic displays.

\end{abstract*}

%%%%%%%%%%%%%%%%%%%%%%%%%%  body  %%%%%%%%%%%%%%%%%%%%%%%%%%
\section{Introduction}
Computer-generated holography (CGH) digitally models the diffraction and propagation of optical waves\cite{Pi2022,Blinder2022}, translating the laws of wave optics into programmable wavefront control, and has emerged as an enabling technology for virtual and augmented reality\cite{Maimone2017,Shi2021,Gopakumar2024,Chen2024}, inverse design of metasurfaces\cite{Jiang2019,Qu2020,Yu2024}, and lithographic fabrication\cite{Bay2010}. Advances in spatial light modulators (SLMs) and wavefront synthesis algorithms have further freed CGH from static physical masks, enabling dynamic and programmable modulation of optical fields\cite{Maimone2017,Tseng2024}. However, achieving real-time hologram generation remains computationally challenging\cite{Blinder2022,Sui2024}. High-quality hologram synthesis is fundamentally an inverse wave-propagation problem constrained by the Helmholtz equation in a homogeneous medium, requiring the inversion of the mapping from the phase distribution at the pupil plane to a target intensity distribution at the image plane\cite{Matsushima2009,Sui2024}. Because the target intensity does not provide complete complex-field boundary conditions, this inverse mapping is generally non-unique, rendering phase retrieval an underdetermined problem\cite{Shechtman2015,Fienup1982}. Conventional CGH therefore typically relies on iterative wavefront optimization to search for phase solutions consistent with physical propagation\cite{Gerchberg1972,Fienup1982,Chakravarthula2019}. Such iterative computation requires repeated numerical evaluation of diffraction operators over high-dimensional optical fields, resulting in substantial computational overhead and latency\cite{Shimobaba2009,Weng2012,Sui2024}. Improving the computational efficiency of this inverse process while preserving high-fidelity wavefront reconstruction is therefore central to real-time computational holography\cite{Shi2021,Shi2022,Blinder2022}.

Neural-network-based computational holography has emerged as a widely explored paradigm for CGH by learning nonlinear mappings between target optical fields and holographic phase distributions from data\cite{Cheremkhin2024,Peng2020,LiuOEA2023,BiancoOEA2024}. Neural networks can transform computationally expensive per-sample iterative optimization into a single forward inference after training, offering a route towards real-time and universal wavefront synthesis\cite{Wu2021,Eybposh2020,Yu2023Asymmetric,Asano2025}. To achieve high-quality hologram generation, convolutional architectures represented by U-Net have been widely adopted\cite{Ronneberger2015,Zhong2024,Dong2023}. However, the interplay between convolutional architectures and end-to-end learning can introduce periodic high-spatial-frequency structures into directly generated holographic phases\cite{Odena2016}. Such structures are difficult to fully suppress through explicit constraints during training and often manifest as pronounced checkerboard phase artefacts. These undesired spatial frequencies are encoded together with the target wavefront onto the SLM, where zero-order leakage and parasitic diffraction components interfere with the reconstructed field\cite{Liu2022Grating}. To obtain high-fidelity experimental reconstructions, existing systems often introduce a blazed grating to deflect the target field into \(+1\) order, and followed by spatial filtering in the Fourier plane to isolate the order\cite{Liu2023DCPNet,Liu2025SFO}. Such carrier-assisted order separation uses only a fraction of the incident optical power, substantially reducing effective optical energy and potentially degrading reconstruction contrast, while adding optical path length and system complexity\cite{Arrizon2002,Liu2022Grating}. Achieving high-fidelity wavefront reconstruction without carrier-based spatial filtering, while retaining the real-time performance and universality of neural holography, therefore remains a key challenge for compact CGH systems\cite{ZhangOEA2021,LiuBitOEA2024,TianOEA2024,Liu2024Wavelet}.

Here, we introduce Holo-former, a lightweight and universal neural--physical holographic framework designed for edge computing to jointly address the computational and optical-efficiency bottlenecks of real-time CGH. Holo-former employs hierarchical Transformer representations to capture spatial correlations within the target optical field and learns a global complex-amplitude wavefront prior for the underdetermined inverse-propagation problem with minimal computational overhead. The predicted complex field then serves as the initial wavefront for a physics-guided projection process, in which a small number of alternating angular-spectrum propagations and physical constraints between the pupil and image planes progressively project the neural prediction onto a phase solution space consistent with wave propagation. The resulting phase-only holograms can directly reconstruct the optical field without additional carrier gratings or Fourier-plane spatial filtering, thereby improving effective optical throughput while simplifying the optical architecture. Furthermore, we deploy the complete pipeline encompassing sensing, hologram generation and optical reconstruction on an NVIDIA Jetson edge platform, enabling end-to-end transformation of dynamic scenes from real-time acquisition and holographic encoding to optical-field reconstruction. By unifying lightweight neural wavefront inference and carrier-free optical reconstruction, Holo-former provides a compact solution for universal, efficient, and edge-native real-time holography.

\section{Result}

\subsection{Framework for grating-free edge hologram synthesis}

\begin{figure}[!t]
  \centering
  \includegraphics[width=\linewidth]{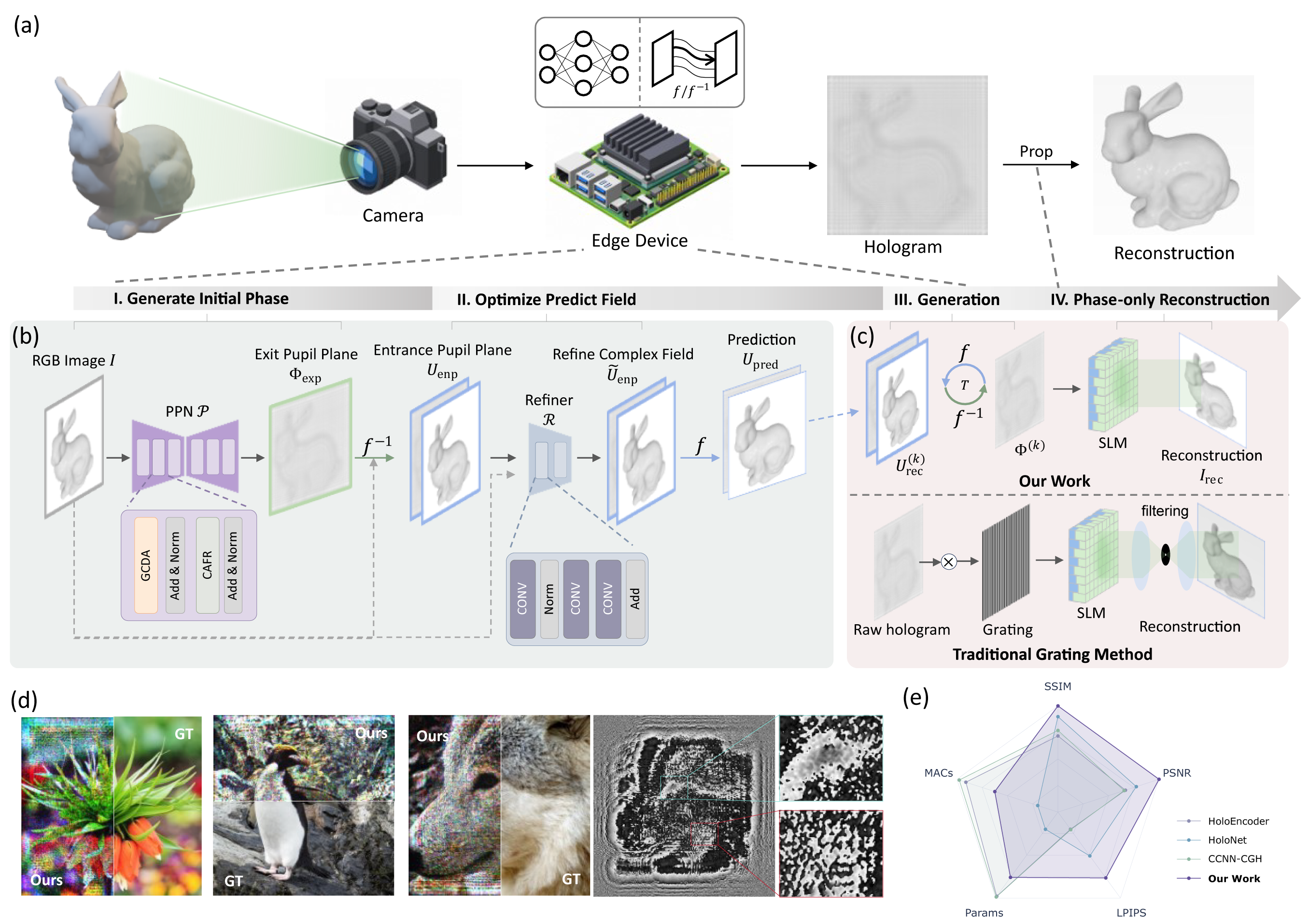}
  \caption{Overview of the Holo-former framework. (a) Real-time hologram generation in a camera-in-the-loop setup, implemented on an embedded computing platform. (b) Phase prediction at the exit pupil plane and optimization of the complex field at the entrance pupil (Stages I and II). (c) Iterative generation of phase-only holograms and their optical reconstruction (Stages III and IV), compared against a traditional approach based on gratings and spatial filtering. (d) Three target--experimental reconstruction comparisons and the phase hologram corresponding to the third example, with two magnified regions. (e) Radar-chart comparison of reconstruction quality and model complexity.}
  \label{fig:overview}
\end{figure}

To enable high-diffraction-efficiency holographic displays on resource-constrained edge devices, we developed the Holo-former framework illustrated in Fig.~\ref{fig:overview}(a). Through a camera-in-the-loop configuration that continuously captures the surrounding environment, Holo-former, deployed on an NVIDIA Jetson platform, converts real-time visual information into carrier-free phase holograms. Under coherent illumination, these holograms directly reconstruct the captured scenes on an observation screen, enabling real-time optical reprojection without additional spatial filtering. Rather than treating neural inference as a complete substitute for wave-optical optimization, Holo-former exploits the reversible propagation of complex optical fields between two planes to decompose the underdetermined hologram synthesis problem into an efficient neural prediction stage and a physically constrained refinement stage. As illustrated in Fig.~\ref{fig:overview}(b), the cascaded architecture, comprising phase-prediction network (PPN), Refiner and a diffraction-based physical constraint module, establishes a physics-guided mapping from RGB images to an initial wavefront solution. The input image is first processed by PPN to predict the phase distribution at the exit pupil plane:
\begin{equation}
\Phi^{\theta}_{\mathrm{exp}}=\mathcal P^{\theta}(I).
\label{eq:exit-pupil-phase}
\end{equation}
Here, \(I\) denotes the input RGB intensity image, \(\mathcal P^{\theta}\) denotes PPN shown in Fig.~\ref{fig:overview}(b), and \(\Phi^{\theta}_{\mathrm{exp}}\) is its predicted exit-pupil phase. By integrating global channel dependency attention (GCDA) and channel attention feature refinement (CAFR) modules, PPN captures spatially distributed wavefront correlations while maintaining a low computational overhead. \(\Phi^{\theta}_{\mathrm{exp}}\) is then combined with the prescribed amplitude distribution to construct a complex optical field, which is back-propagated to the entrance pupil plane to obtain an initial wavefront estimate. Let \(f\) denote forward propagation from the entrance pupil to the exit pupil, and \(f^{-1}\) the corresponding backward-propagation operator (see \textbf{Materials and Methods} for details of the propagation model). The initial entrance-pupil field can be expressed as:
\begin{equation}
U^{\theta}_{\mathrm{enp}}
=f^{-1}\!\left(\sqrt I\,\mathrm{e}^{i\Phi^{\theta}_{\mathrm{exp}}}\right).
\label{eq:entrance-pupil-field}
\end{equation}
The result \(U^{\theta}_{\mathrm{enp}}\) contains both amplitude and phase which is determined by the predicted \(\Phi^{\theta}_{\mathrm{exp}}\), but backward propagation alone does not ensure that displaying only its phase will recover the prescribed intensity. Refiner further corrects this estimate through learned wavefront refinement, after which forward diffraction propagation models the resulting holographic reconstruction in physical space. To incorporate the image intensity alongside the back-propagated field, the two are concatenated along the channel dimension and supplied to the Refiner:
\begin{equation}
\widetilde U^{\theta}_{\mathrm{enp}}
=\mathcal R\!\left(\operatorname{Concat}[U^{\theta}_{\mathrm{enp}},I]\right).
\label{eq:refined-entrance-pupil-field}
\end{equation}
Here, \(\mathcal R\) denotes Refiner, \(\operatorname{Concat[\cdot]}\) denotes channel-wise concatenation, and \(\widetilde U^{\theta}_{\mathrm{enp}}\) is the refined entrance-pupil complex field. Unlike a direct extraction of the phase of \(U^{\theta}_{\mathrm{enp}}\), this refinement can adjust both field components using the information carried by \(I\). Forward propagation then transfers the refined field to the exit pupil:
\begin{equation}
U^{\theta}_{\mathrm{pred}}
=f\!\left(\widetilde U^{\theta}_{\mathrm{enp}}\right).
\label{eq:predict-complex-field}
\end{equation}
where \(U^{\theta}_{\mathrm{pred}}\) is the resulting holographic reconstruction in physical space and provides the initial exit-pupil field for phase-only conversion. In particular, this forward step allows changes to both the amplitude and phase of \(\widetilde U^{\theta}_{\mathrm{enp}}\) to affect the initialization.

As shown in Fig.~\ref{fig:overview}(c), since practical holographic displays typically employ phase-only SLMs, the complex-amplitude field at the entrance pupil plane must be converted into a phase-only hologram—a process that eliminates the need for the grating and filtering systems required in conventional setups. To accomplish this, we introduce an alternating-projection procedure that iteratively enforces the phase-only modulation constraint and the desired optical field distribution (see \textbf{Materials and Methods} for details of the phase-only hologram generation). A phase-only hologram \(\Phi_{\mathrm{holo}}\) is extracted from the complex amplitude \(U^{\theta}_{\mathrm{pred}}\). Accordingly, the ideal reconstructed intensity follows from the final propagated field:
\begin{equation}
I_{\mathrm{rec}}
=\left|f\!\left(\exp[i\Phi_{\mathrm{holo}}]\right)\right|^2.
\label{eq:reconstructed-intensity}
\end{equation}

Fig.~\ref{fig:overview}(d) presents three experimental optical reconstructions alongside their reference images, demonstrating faithful recovery of object contours and scene details without carrier gratings or Fourier-plane spatial filtering. The magnified phase-hologram regions reveal no conspicuous periodic structures, suggesting effective suppression of unwanted spatial-frequency components that could otherwise contribute to parasitic diffraction. This enables direct phase-only modulation while simplifying the optical architecture and potentially improving usable optical throughput. Furthermore, Fig.~\ref{fig:overview}(e) highlights the favourable balance between reconstruction fidelity and computational efficiency, with competitive structural similarity index (SSIM), peak signal-to-noise ratio (PSNR), and learned perceptual image patch similarity (LPIPS) achieved using a compact network architecture\cite{Wu2021,Peng2020,Zhong2024}. Together, these results demonstrate the potential of Holo-former for high-fidelity, grating-free holographic reconstruction, with detailed numerical and experimental evaluations presented in the following sections.

\subsection{Neural Network architecture}

Although U-Net-based CGH models can generate holograms rapidly, their reliance on local convolutional operations can make long-range dependencies between the target image and its hologram challenging to learn. To represent these relationships while retaining multiscale feature fusion, we implement the PPN as a U-shaped multiscale network with Transformer blocks at successive resolutions. Features are progressively extracted along the downsampling path and fused with features at matching resolutions through skip connections during upsampling. The network predicts the exit-pupil phase \(\Phi^{\theta}_{\mathrm{exp}}\). Each Transformer block pairs GCDA, which models global relationships among feature channels, with CAFR, which provides local feature processing. GCDA serves as the attention component, whereas CAFR replaces the conventional position-wise feed-forward network with a feature-refinement path that incorporates local spatial information.

Free-space diffraction couples spatially separated regions of the wavefront, so predicting a holographic phase requires the network to represent global dependencies. We therefore use GCDA to model these dependencies across feature channels, using information from the full spatial extent of each feature map rather than forming attention relationships between pairs of spatial positions. At a given resolution, let the normalized input feature map be \(\boldsymbol F\in\mathbb R^{h\times w\times c}\), where \(h\), \(w\), and \(c\) denote its height, width, and channel count and we set \(n=hw\).To supply the global channel-attention calculation with locally contextualized features, we use dynamic convolutional adaptive calibration (DCAC) to generate the query, key, and value features from \(\boldsymbol F\). Firstly, a \(1\times1\) convolution mixes and projects channel information independently at each spatial position while preserving the feature-map resolution. This provides the channel representations for attention without mixing neighboring positions at this step. Then, Grouped convolution is used to incorporate local spatial context into these features; processing channel groups separately reduces the filtering cost relative to a dense convolution. After flattening the spatial dimensions, the query, key, and value matrices \(\boldsymbol Q\), \(\boldsymbol K\), and \(\boldsymbol V\) have dimensions \(c\times n\). GCDA computes the channel-attention matrix as:
\begin{equation}
\boldsymbol A_{\mathrm c}
=\operatorname{softmax}\!\left(\tau\boldsymbol Q\boldsymbol K^{\mathsf T}\right).
\label{eq:gcda}
\end{equation}
where \(\boldsymbol A_{\mathrm c}\in\mathbb R^{c\times c}\) denotes channel-attention map and the softmax is applied along the key-channel dimension that normalizing the attention weights for each query channel. The learnable scaling coefficient \(\tau\) which is initialized to 1 allows the network to adjust the magnitude of the attention scores during training that thus the selectivity of the channel-attention weights. The attention matrix is applied to the value features:
\begin{equation}
\boldsymbol Z
=\boldsymbol A_{\mathrm c}\boldsymbol V.
\label{eq:gcda-output}
\end{equation}

\begin{figure}[t!]
  \centering
  \includegraphics[width=\linewidth]{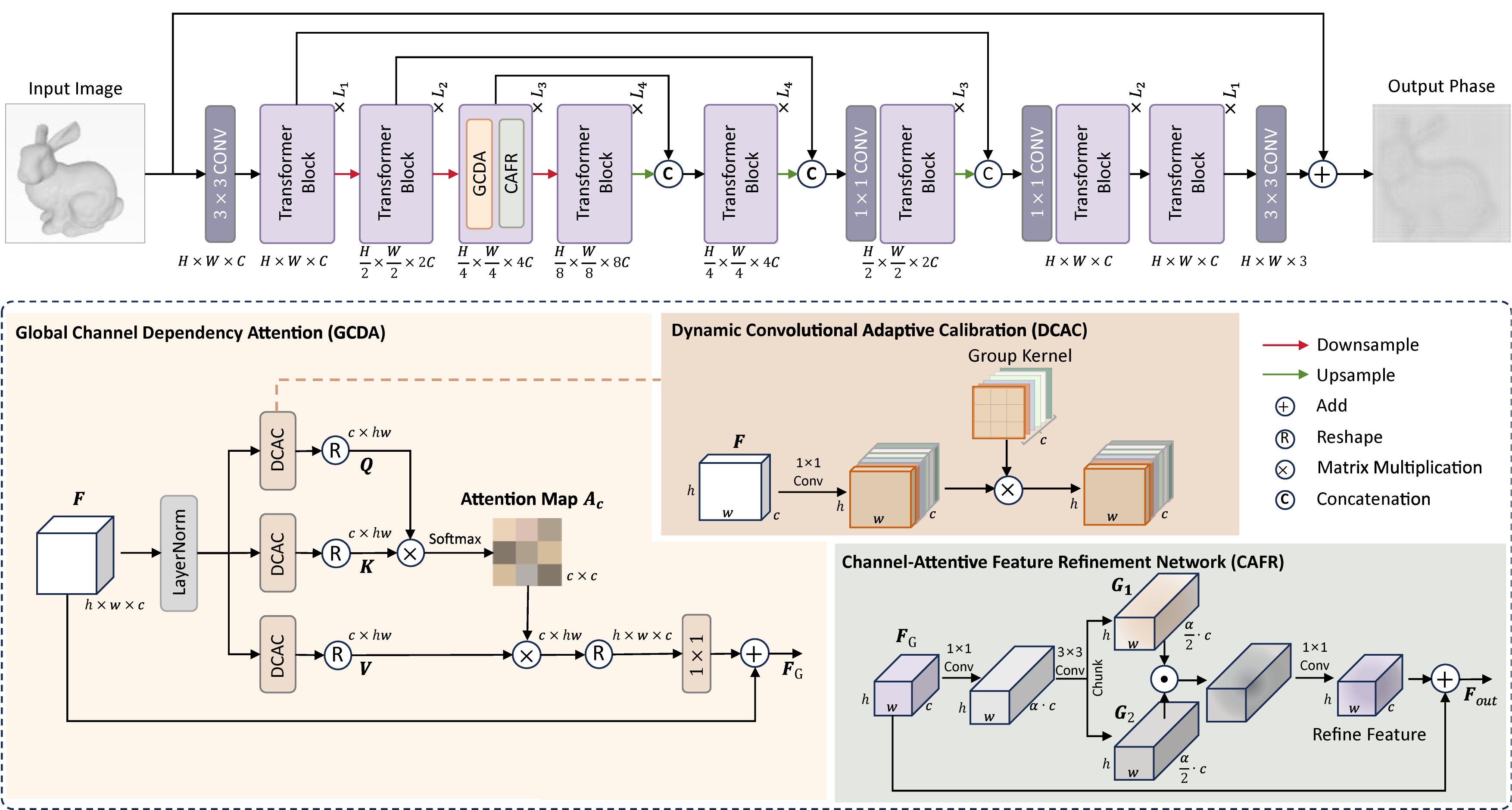}
  \caption{Architecture of the phase-prediction network (PPN). The downsampling and upsampling paths are linked by skip connections at matching resolutions. Each Transformer block combines global channel dependency attention (GCDA) and channel-attentive feature refinement (CAFR). Dynamic convolutional adaptive calibration (DCAC) generates locally contextualized query, key, and value features for GCDA.}
  \label{fig:architecture}
\end{figure}

\noindent where \(\boldsymbol Z\in\mathbb R^{c\times n}\) denotes the aggregated feature representation. Since \(\boldsymbol Q\boldsymbol K^{\mathsf T}\) is formed using all \(n\) spatial positions, the channel relationships in \(\boldsymbol A_{\mathrm c}\) incorporate global spatial information. The leading attention products scale as \(O(nc^2)\) compared with \(O(n^2c)\) for full spatial attention. The memory required to store the attention map correspondingly scales as \(O(c^2)\) rather than \(O(n^2)\). The attention features are restored to the \(h\times w\times c\) layout projected using a \(1\times1\) convolution and added to the block input to produce \(\boldsymbol F_{\mathrm G}\).

Although GCDA captures global channel relationships, local spatial interactions are also needed to refine
features around neighboring positions. Therefore, we use CAFR to provide a complementary feature-refinement path after GCDA. Unlike a position-wise FFN which transforms channels independently at each spatial position, CAFR explicitly combines channel transformation with local spatial mixing. The channel dimension is first expanded from \(c\) to \(\alpha \cdot c\) by a \(1\times1\) convolution, where \(\alpha\) is the channel expansion ratio. This pointwise operation mixes and expands the channel features while preserving the spatial grid. A \(3\times3\) convolution then incorporates information from neighboring positions. The resulting features are split into two channel groups \(\boldsymbol G_1\) and \(\boldsymbol G_2\), each with \(\frac{\alpha}{2} \cdot c\) channels. Their element-wise product creates a content-dependent multiplicative interaction, so the refined response at each position depends jointly on both feature groups. A final \(1\times1\) projection \(\Pi\) maps the modulated features back to \(c\) channels and the result is added to the GCDA output through a residual connection. The CAFR refined feature \(\boldsymbol F_{\mathrm{out}}\) can be expressed as:
\begin{equation}
\boldsymbol F_{\mathrm{out}}
=\boldsymbol F_{\mathrm G}
+\Pi\!\left(\boldsymbol G_1\odot\boldsymbol G_2\right),
\label{eq:cafr}
\end{equation}
where \(\boldsymbol F_{\mathrm G}\) is the feature map produced by GCDA and \(\odot\) denotes element-wise multiplication. This gated interaction complements GCDA's global channel relationships with local and input-dependent feature modulation.

The PPN uses four successive resolution levels along its downsampling path. The initial channel count is \(C=12\), and the numbers of Transformer blocks from the highest to the lowest resolution are \((L_1,L_2,L_3,L_4)=(2,3,3,4)\)
More blocks are assigned to deeper levels, where the features represent information from broader image regions and the spatial dimensions are smaller. This allocation provides additional processing for increasingly global features while keeping the added attention computation lower than it would be at the highest resolution. The upsampling path mirrors the multiscale layout, with skip connections linking features at matching resolutions.

\subsection{High-fidelity holographic reconstruction with suppressed phase periodicity}

\begin{figure}[!t]
  \centering
  \includegraphics[width=\linewidth]{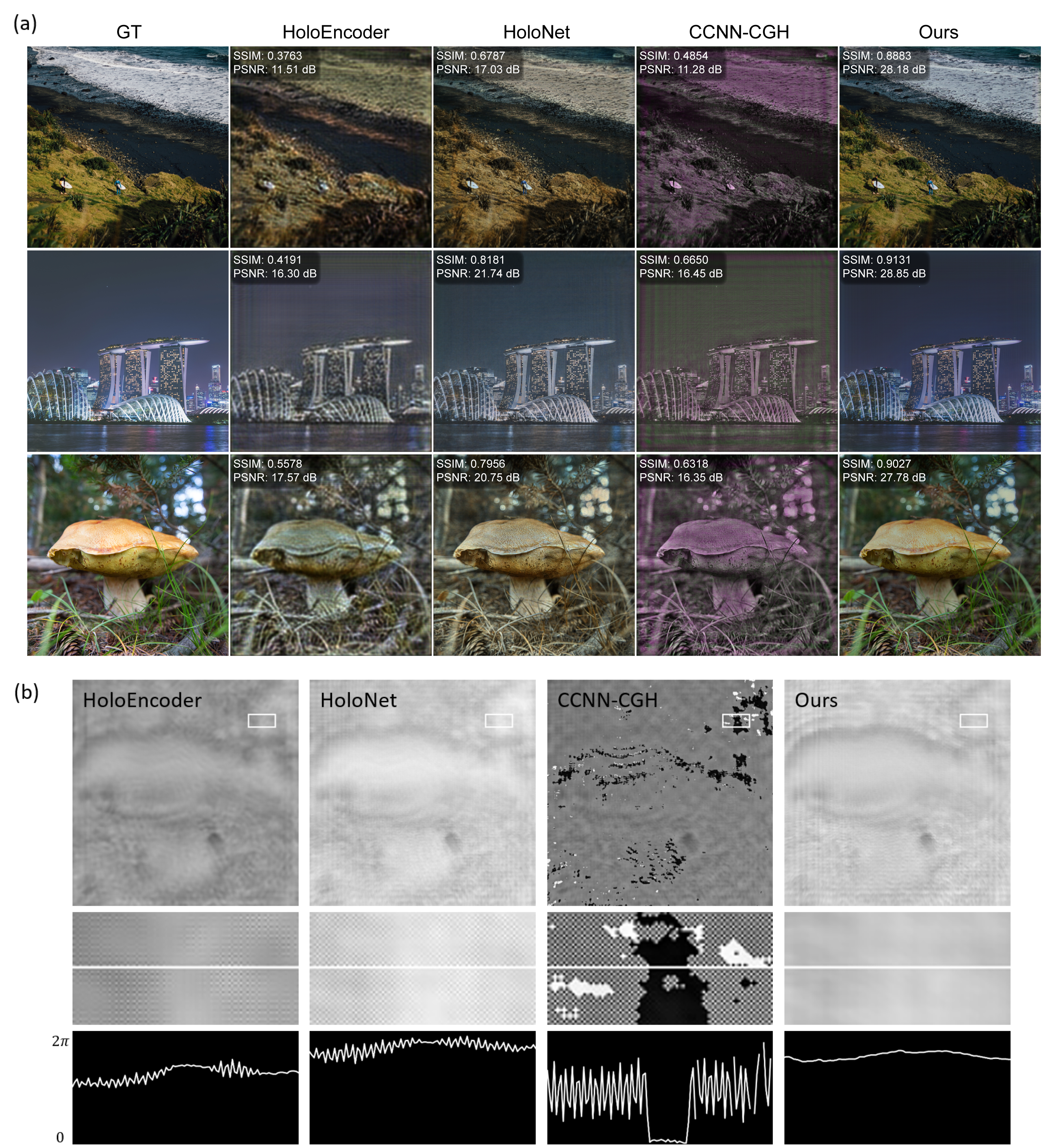}
  \caption{Numerical reconstruction and phase-hologram comparison on DIV2K dataset. (a) Reference images and simulated reconstructions from HoloEncoder\cite{Wu2021}, HoloNet\cite{Peng2020}, CCNN-CGH\cite{Zhong2024}, and our method (left to right); SSIM and PSNR are shown for each example. (b) Red-channel phase holograms corresponding to the third example in (a). The marked regions are magnified below each hologram and the bottom row shows phase profiles extracted along the indicated lines.}
  \label{fig:simulation}
\end{figure}

We first systematically evaluated the numerical reconstruction performance of Holo-former on the DIV2K\cite{Agustsson_2017_CVPR_Workshops} dataset to assess its ability to synthesize high-fidelity holographic wavefronts across natural scenes with diverse spatial-frequency distributions. Fig.~\ref{fig:simulation}(a) presents representative reconstructions alongside those obtained using three established neural holographic methods: HoloEncoder\cite{Wu2021}, HoloNet\cite{Peng2020} and CCNN-CGH\cite{Zhong2024}. Holo-former consistently reproduces intricate textures, well-defined object boundaries and spatially varying colour information with substantially higher fidelity to the reference images (see \textbf{Materials and Methods} for details of training). By contrast, HoloEncoder exhibits pronounced texture degradation and chromatic distortions, whereas CCNN-CGH suffers from substantial structural artefacts and colour shifts. Although HoloNet largely preserves the global scene geometry, its ability to recover fine spatial details remains limited. Holo-former, in contrast, simultaneously preserves global structural coherence and local spatial information, yielding reconstructions that more closely reproduce the target intensity distributions. These observations suggest that combining hierarchical wavefront representations with physics-guided refinement effectively captures the non-local spatial dependencies inherent to diffractive optical propagation, without requiring excessively large and computationally demanding neural architectures.

Beyond image-domain fidelity, the spatial organization of the holographic phase provides further insight into the physical characteristics of the synthesized wavefronts. As shown in Fig.~\ref{fig:simulation}(b), the red-channel phase holograms reveal pronounced differences in spatial-frequency structure among the evaluated methods. The baseline approaches exhibit varying degrees of periodic phase modulation, with CCNN-CGH displaying particularly severe checkerboard-like discontinuities and rapid phase oscillations. Such structured phase variations can introduce unwanted spatial-frequency components, potentially redistributing optical energy into parasitic diffraction orders and compromising phase-only reconstruction. By contrast, Holo-former generates a more spatially continuous phase distribution, with substantially suppressed periodic structures in the magnified regions and smoother one-dimensional phase profiles. This behaviour is consistent with the underlying neural--physical architecture, in which a learned complex-amplitude wavefront prior provides an informed initialization for the underdetermined inverse-propagation problem, while subsequent few-step angular-spectrum projections progressively enforce consistency with the governing diffraction physics.

The quantitative evaluation in Table~\ref{tab:simulation} further corroborates these qualitative improvements. Holo-former achieves an average SSIM of 0.9286, a PSNR of 28.55~dB, and an LPIPS of 0.1477, outperforming all three baseline methods across structural, pixel-level and perceptual reconstruction metrics. Compared with HoloNet, the strongest competing method in terms of reconstruction fidelity, Holo-former improves SSIM by 15.7\%, increases PSNR by 8.11~dB and reduces perceptual error by 52.3\%. Notably, these improvements are achieved with only $8.7\times10^{5}$ trainable parameters, approximately 70.0\% fewer than HoloNet, and a computational cost of 79.02~GMACs, representing a 53.1\% reduction. Although HoloEncoder and CCNN-CGH employ smaller architectures, their substantially lower reconstruction accuracy highlights the limitations of aggressive model compression without adequately capturing the global interactions of diffractive wavefields. Holo-former instead achieves a more favourable balance between optical reconstruction fidelity and computational efficiency, demonstrating that high-quality neural holography need not rely on increasingly overparameterized networks. Together, its high reconstruction accuracy, reduced visible phase periodicity and compact model footprint establish a promising foundation for high-fidelity, grating-free holographic synthesis on resource-constrained edge platforms.

\begin{table}[htbp]
  \centering
  \caption{Quantitative comparison of hologram-generation methods on DIV2K dataset. The best performance is marked in bold.}
  \label{tab:simulation}
  \begin{tabular}{lccccc}
    \hline
    Method & SSIM$\uparrow$ & PSNR$\uparrow$ & LPIPS$\downarrow$ & Params$\downarrow$ & GMACs$\downarrow$\\
    \hline
    HoloEncoder    & 0.5937 & 16.61 & 0.5058 & 7.4$\times 10^5$ & 18.74\\
    HoloNet & 0.8024 & 20.44 & 0.3097& 2.9$\times 10^6$ & 168.55\\
    CCNN-CGH       & 0.6536 & 16.16 & 0.5028 & $\mathbf{4.3}\times \mathbf{10}^{\mathbf{4}}$ & \textbf{4.95}\\
    Our work       & \textbf{0.9286} & \textbf{28.55} & \textbf{0.1477} & 8.7$\times 10^5$ & 79.02\\
    \hline
  \end{tabular}
\end{table}

\subsection{Optical validation of grating-free holography}

\begin{figure}[!t]
  \centering
  \includegraphics[width=\linewidth]{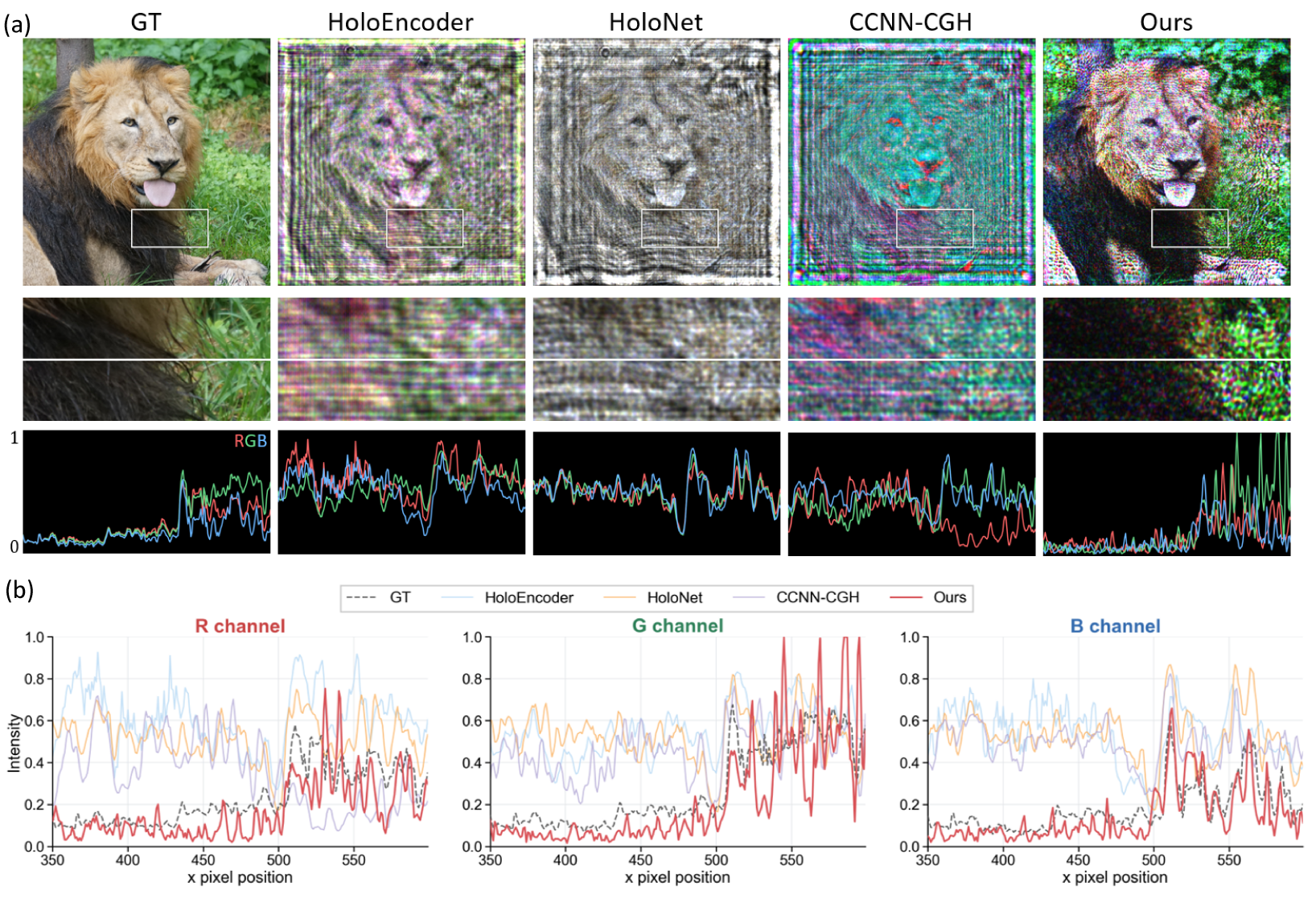}
  \caption{Grating-free optical reconstruction and pixel-intensity profile comparison for a representative target scene. (a) Ground-truth image and experimentally captured optical reconstructions of a lion scene obtained using HoloEncoder\cite{Wu2021}, HoloNet\cite{Peng2020}, CCNN-CGH\cite{Zhong2024} and Holo-former (Ours).The second row shows magnified views of the regions marked by white rectangles, highlighting local texture preservation, chromatic fidelity, and reconstruction artefacts. The third row presents normalized red, green and blue intensity profiles extracted along the horizontal lines indicated in the enlarged regions. (b) Comparison of normalized intensity distributions along the selected horizontal cross-section for the red, green and blue channels. The grey dashed curves denote the ground-truth intensity profiles, whereas the coloured curves correspond to the four reconstruction methods. Holo-former more closely reproduces the low-intensity background and the principal intensity transition, while retaining localized fluctuations associated with coherent optical reconstruction.}
  \label{fig:experiment}
\end{figure}

Fig.~\ref{fig:experiment}(a) presents experimental optical reconstructions of a representative lion scene obtained using Holo-former and three established neural holographic methods (see \textbf{Materials and Methods} for details of the experimental set-up). Without introducing carrier gratings or Fourier-plane spatial filtering, Holo-former recovers the characteristic facial features, natural colour distribution and pronounced contrast between the dark mane and surrounding vegetation . By comparison, HoloEncoder suffers from substantial chromatic distortions and granular artefacts, HoloNet exhibits reduced colour saturation accompanied by coherent ripple patterns, and CCNN-CGH produces pronounced grid-like distortions that obscure fine structural details. The enlarged regions further reveal the differences in local wavefront reconstruction: whereas the baseline methods exhibit blurred textures, periodic interference patterns and reduced contrast, Holo-former better preserves the intensity transition across the mane–grass boundary, despite residual speckle noise. 

To quantitatively examine these differences, Fig.~\ref{fig:experiment}(b) compares the normalized intensity profiles of the reconstructed red, green and blue channels with those of the ground truth along the selected horizontal cross-section. The baseline methods exhibit elevated background intensities and deviations from the target colour distributions, indicating reduced local contrast and increased reconstruction errors. In contrast, Holo-former more closely reproduces the low-intensity background and captures the principal intensity transition near \(x\approx510\) pixels, although localized fluctuations remain in the high-intensity region. These results demonstrate that the proposed neural–physical framework preserves recognizable scene content and colour contrast under direct phase-only modulation, without relying on carrier-assisted diffraction-order separation. By dispensing with blazed gratings and Fourier-plane filtering, Holo-former also simplifies the optical reconstruction architecture, providing a practical route towards compact, grating-free holographic displays.

\subsection{Embedded deployment and reconstruction of camera-acquired scenes}

\begin{figure}[!b]
  \centering
  \includegraphics[width=\linewidth]{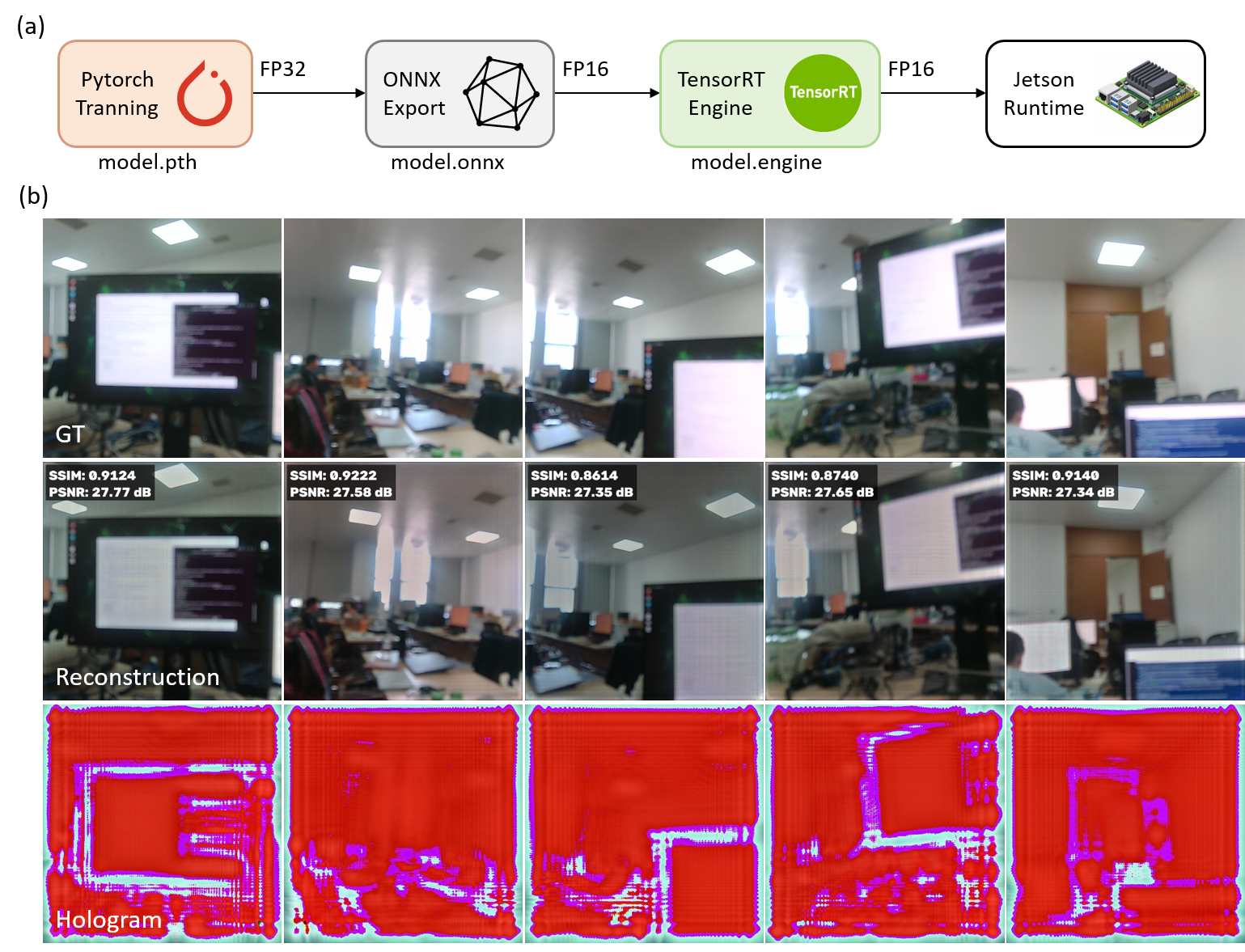}
  \caption{Embedded deployment and numerical reconstruction of camera-acquired scenes. (a) Workflow for FP16 quantization and NVIDIA Jetson deployment. (b) Camera-acquired laboratory scenes (left), composite visualizations of their RGB phase holograms (center), and corresponding numerical reconstructions (right); SSIM and PSNR are shown for each example.}
  \label{fig:jetson}
\end{figure}

To assess whether the Holo-former can operate in a compact camera-driven system, we deployed it on an NVIDIA Jetson embedded computing platform and evaluated both inference performance and reconstructions from camera-acquired scenes. Generating holograms locally reduces reliance on a desktop GPU, but the limited computing capacity and memory of an embedded platform make efficient inference essential. We therefore combined FP16-enabled inference with TensorRT optimization. As illustrated in Fig.~\ref{fig:jetson}(a), the model was trained in FP32 using PyTorch, exported through ONNX, compiled into a TensorRT engine, and executed on the Jetson device.

Table~\ref{tab:deployment} quantifies the effect of this optimization. Inference throughput increased from approximately 6 to 12 frames s\(^{-1}\), while peak GPU memory use decreased from approximately 1971 to 416 MB. On the DIV2K evaluation, the optimized implementation achieved an SSIM of 0.8424, compared with 0.9186 for the FP32 implementation. The serialized TensorRT engine occupied 21.72 MB, versus 3.33 MB for the original model file. Thus, the optimized implementation doubles inference throughput and substantially reduces working memory, with the changes in reconstruction quality and stored file size reported alongside these gains.

Fig.\ref{fig:jetson}(b) shows five camera-acquired indoor laboratory scenes, their corresponding numerical reconstructions, and RGB-composite visualizations of the generated phase holograms. Across these examples, the reconstructions preserve the overall scene layout, including the boundaries of monitors, windows, desks, and doors, and retain the main color distribution of the input images. The SSIM and PSNR values shown in the figure further support the close agreement between the reconstructions and camera images, although the reconstructions are slightly darker overall. Together with the measured on-device inference speed, these results provide a practical route toward real-time hologram generation from camera-acquired scenes.

\begin{table}[ht]
  \centering
  \caption{Embedded inference quality and resource use before and after FP16 TensorRT optimization on an NVIDIA Jetson device. GPU memory and stored model or engine sizes are reported in MB.}
  \label{tab:deployment}
  \begin{tabular}{lcccc}
    \hline
    Method & SSIM$\uparrow$ & FPS$\uparrow$ & GPU-MEM (MB)$\downarrow$ & Storage Memory (MB)$\downarrow$ \\
    \hline
    Origin(FP32) & \textbf{0.9286} & $\sim$6  & $\sim$1971 & \textbf{3.33} \\
    Opti.(FP16)  & 0.8424 & \textbf{$\sim$12} & \textbf{$\sim$416}  & 21.72 \\
    \hline
  \end{tabular}
\end{table}

\section{Conclusions}

In summary, we developed Holo-former, a neural--physical framework for phase-only hologram generation without carrier gratings and Fourier-plane spatial filtering. Holo-former combines a hierarchical Transformer-based phase-prediction network with complex-field refinement and physics-guided amplitude-constraint projections. This combination uses a learned wavefront prior to initialize hologram synthesis and free-space propagation to refine the predicted field under optical constraints. Numerical comparisons on DIV2K show improved reconstruction quality over the evaluated baseline methods, while the generated phase holograms exhibit fewer conspicuous periodic or grid-like artifacts. Grating-free optical experiments produce recognizable reconstructions with preserved scene structure and color, and camera-acquired laboratory scenes are successfully processed using the deployed model. Together, these results demonstrate that neural prediction, physical refinement, and phase-only encoding can be combined in a single hologram-generation pipeline.

The Jetson deployment further demonstrates the feasibility of local hologram inference on an embedded platform. FP16 TensorRT optimization improves inference throughput and reduces memory use, although with a measurable loss in reconstruction quality. Residual speckle and local intensity deviations also remain in the optical reconstructions, and the complete camera-to-reconstruction frame rate has not yet been established. Further work should improve robustness to these optical artifacts, narrow the quality--efficiency trade-off under reduced-precision inference, and evaluate the complete camera-driven system under end-to-end operating conditions. These advances would help move carrier-free holography toward compact display systems that combine local computation with a simplified optical path.s

\section{Materials and methods}

\subsection{Forward-propagation model of Holo-former}

The propagation of coherent optical fields in free space was modelled using the angular spectrum method, which provides a wave-optical description of diffraction without invoking the paraxial approximation. Under monochromatic illumination, the complex optical field $U(x,y,z)$ satisfies the scalar Helmholtz equation

\begin{equation}
\nabla^{2}U(x,y,z)+k^{2}U(x,y,z)=0,
\label{eq:helmholtz}
\end{equation}
where $k=2\pi/\lambda$ is the wavenumber and $\lambda$ denotes the wavelength in free space. The complex field at the modulation plane is expressed as $U_0(x,y)=A_0(x,y)\exp[i\phi_0(x,y)]$, where $A_0$ and $\phi_0$ represent the amplitude and phase distributions, respectively. By decomposing the incident field into its constituent plane-wave components, the propagated field at an axial distance $z$ can be calculated as

\begin{equation}
U_z(x,y)=\mathcal{P}_z\{U_0(x,y)\}
=\mathcal{F}^{-1}
\left\{
\mathcal{F}\{U_0(x,y)\}
H(f_x,f_y;z)
\right\},
\label{eq:asm}
\end{equation}
where $\mathcal{F}$ and $\mathcal{F}^{-1}$ denote the two-dimensional Fourier transform and its inverse, respectively, and $\mathcal{P}_z$ represents the free-space propagation operator. The angular-spectrum transfer function is given by

\begin{equation}
H(f_x,f_y;z)=
\exp\left[
i2\pi z
\sqrt{\frac{1}{\lambda^2}-f_x^2-f_y^2}
\right],
\label{eq:asm_transfer}
\end{equation}
where $f_x$ and $f_y$ are the transverse spatial frequencies. Only propagating components satisfying $f_x^2+f_y^2\leq 1/\lambda^2$ were retained in the numerical implementation, with evanescent components excluded. The reconstructed intensity distribution is obtained from

\begin{equation}
I_z(x,y)=\left|\mathcal{P}_z\{U_0(x,y)\}\right|^2.
\label{eq:reconstructed_intensity}
\end{equation}
In the simulations, the Holo-former-based holography approach employs a minimum transverse sampling interval of 8 $\mu$m. The illumination consists of monochromatic light with a wavelength of 635 nm. The hologram has a resolution of $1024 \times 1024$ pixels, and the distance to the sensor is 20 cm.

\subsection{Phase-only generation}
We initialize the exit-pupil field as \(U_{\mathrm{rec}}^{(0)}=U^{\theta}_{\mathrm{pred}}\), where the superscript \((0)\) denotes the state before the first update. For \(k=0,\ldots,T-1\), with \(T\) denoting the number of updates, \(U_{\mathrm{rec}}^{(k)}\) is the current exit-pupil field. Its phase is retained while its amplitude is replaced by \(\sqrt I\) and backward propagation then produces the entrance-pupil field:
\begin{equation}
U_{\mathrm{back}}^{(k)}
=f^{-1}\!\left(\sqrt I\,
\mathrm{e}^{i\angle\!\left(U_{\mathrm{rec}}^{(k)}\right)}\right).
\label{eq:projection-backward}
\end{equation}
Here, \(\angle(\cdot)\) extracts the phase of a complex field, and \(U_{\mathrm{back}}^{(k)}\) is the field obtained after imposing the exit-pupil amplitude constraint. Because the SLM can display phase but not this field's amplitude, the entrance-pupil phase is extracted as:
\begin{equation}
\Phi^{(k)}
=\angle\!\left(U_{\mathrm{back}}^{(k)}\right).
\label{eq:projection-phase}
\end{equation}
Representing this phase by \(\mathrm{e}^{i\Phi^{(k)}}\) imposes unit amplitude at the SLM. Its forward propagation produces the exit-pupil field used in the next update:
\begin{equation}
U_{\mathrm{rec}}^{(k+1)}
=f\!\left(\mathrm{e}^{i\Phi^{(k)}}\right).
\label{eq:projection-forward}
\end{equation}
After \(T\) updates, the final SLM phase-only pattern is \(\Phi_{\mathrm{holo}}=\Phi^{(T-1)}\).

\subsection{Training procedures}

The phase-prediction network and Refiner were trained on the DIV2K dataset using the neural prediction and field-refinement stages. Each color image was center-cropped to $800 \times 800$ pixels and then padded to $1024 \times 1024$ pixels to facilitate numerical wave-propagation calculations near the image boundaries.

Training was performed on an NVIDIA TITAN RTX GPU with 24~GB of memory for 50 epochs. We used the Adam optimizer with a cosine-annealing learning-rate schedule, decreasing the learning rate from $1 \times 10^{-3}$ to $1 \times 10^{-4}$. The batch size was 1, and gradients were accumulated over eight iterations, corresponding to an effective batch size of 8.

The network was optimized by comparing the amplitude $A_{\mathrm{pred}} = |U_{\mathrm{pred}}|$ of the predicted complex field with the target amplitude $\sqrt{I}$, where $I$ denotes the input image intensity. To balance pixel-wise fidelity and structural similarity, we used a weighted loss comprising mean squared error (MSE), structural similarity (SSIM), and multi-scale structural similarity (MS-SSIM):
\begin{equation}
\begin{aligned}
\mathcal{L}
={}& \alpha\,\mathrm{MSE}\!\left(A_{\mathrm{pred}}, \sqrt{I}\right) + \beta \left[1-\mathrm{SSIM}\!\left(A_{\mathrm{pred}}, \sqrt{I}\right)\right] + \gamma \left[1-\mathrm{MS\text{-}SSIM}\!\left(A_{\mathrm{pred}}, \sqrt{I}\right)\right],
\end{aligned}
\label{eq:training_loss}
\end{equation}
where $\alpha=0.2$ and $\beta=\gamma=0.4$. The MSE term penalizes pixel-wise amplitude errors, whereas the SSIM and MS-SSIM terms encourage structural consistency at single and multiple scales.

\begin{figure}[!htbp]
  \centering
  \includegraphics[width=0.7\linewidth]{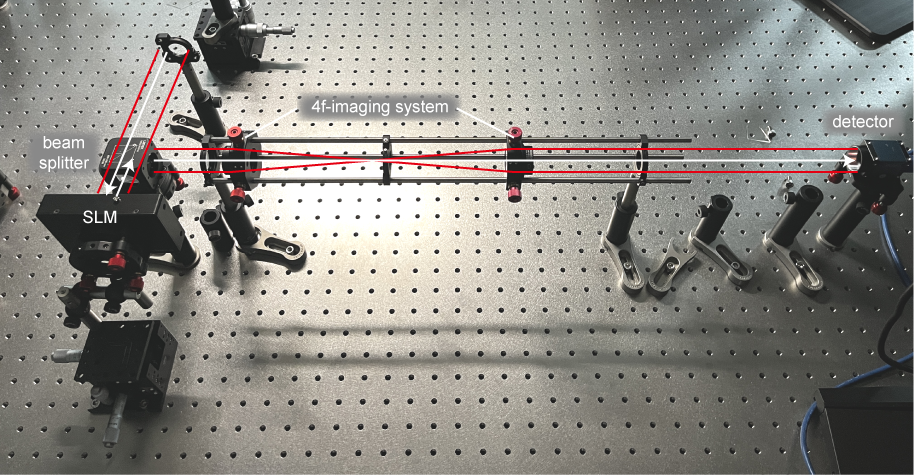}
  \caption{Photograph of the experimental setup. A linearly polarized, collimated laser beam first passed through a beam splitter and was directed onto a phase-only SLM. The wavefront, modulated by a hologram, was then introduced into a 4f optical system, propagates via diffraction over a distance of 20 cm to an imaging plane, and was finally captured by a camera.}
  \label{fig:setup}
\end{figure}

\subsection{Experimental set-up}

As illustrated in Fig.~\ref{fig:setup}, a holographic display prototype was implemented through optical experiments. The optical source used in the experiments was a supercontinuum laser (SC-PRO-M-PP, Wuhan Yangtze Soton Laser Co., Ltd., Wuhan, China). Spectral filtering was performed using a 25.4-mm-diameter bandpass filter (MBF10 series, Shenzhen Lubon Optical Technology Co., Ltd. (LBTEK), Shenzhen, China), with a centre wavelength of $635 \pm 2$~nm and a full width at half maximum (FWHM) of $10 \pm 2$~nm. Spatial filtering was implemented using a precision pinhole (PS1-20H, LBTEK) with an aperture diameter of $20 \pm 2$~$\mu$m. A non-polarizing beam-splitter cube (MBS1355-A, LBTEK), with a splitting ratio of 50:50, was used for beam splitting. Scene acquisition was performed using a colour industrial camera (MER2-160-249U3C-HS, DAHENG IMAGING, Beijing, China), featuring a resolution of $1440 \times 1080$ pixels and a pixel pitch of $3.45$~$\mu$m. The generated phase-only holograms were displayed on a reflective liquid-crystal spatial light modulator (HDSLM80R Plus, UPOLabs, Shanghai Realic Information Technology Co., Ltd., Shanghai, China), comprising $1920 \times 1200$ addressable pixels with a pixel pitch of $8$~$\mu$m. During holographic reconstruction, a spatially uniform beam with a diameter of approximately $10$~mm was directed onto the SLM at normal incidence. The phase-modulated wavefront subsequently propagated over a free-space distance of $20$~cm before being recorded by the camera.

\section*{Acknowledgements}
We are grateful for financial supports National Natural Science Foundation of China (grant no. 62535008, 62405076); the Guangdong Major Project of Basic Research (2025B0303000008); the Guangdong Basic and Applied Basic Research Foundation (2025A1515011713); the Shenzhen Science and Technology Program (no. JCYJ20240813104929039, JCYJ20250604145557075).

\section*{Disclosures}
The authors declare no conflicts of interest.

\section*{Author contributions}
S.W. conceived the initial idea. Y.G., and N.C. performed the design and training of the model, assisted by Y.S., H.W., R.W., and S.W.. Y.G., and N.C. worked on the analysis of the resulting models. Y.S., and N.C. conducted the imaging test. All the authors contributed to the preparation of the manuscript. S.W. supervised the research.

\section*{Data availability}
Data underlying the results presented in this paper are not publicly available at this time but may be obtained from the authors upon reasonable request.

%%%%%%%%%%%%%%%%%%%%%%% References %%%%%%%%%%%%%%%%%%%%%%%%%

%%%%%%%%%% If using BibTeX:
\bibliography{sample}

%%%%%%%%%% If preparing manually:
% \begin{thebibliography}{1}
% \newcommand{\enquote}[1]{``#1''}

% \bibitem{Zhang:14}
% Y.~Zhang, S.~Qiao, L.~Sun, Q.~W. Shi, W.~Huang, L.~Li, and Z.~Yang,
%   \enquote{Photoinduced active terahertz metamaterials with nanostructured
%   vanadium dioxide film deposited by sol-gel method,}
%   {\protect\JournalTitle{Optics Express}} \textbf{22}, 11070--11078 (2014).

% \bibitem{Optica}
% {Optica}, \enquote{{Optica Publishing Group},}
%   \url{http://www.opg.optica.org}.

% \bibitem{FORSTER2007}
% P.~Forster, V.~Ramaswamy, P.~Artaxo, T.~Bernsten, R.~Betts, D.~Fahey,
%   J.~Haywood, J.~Lean, D.~Lowe, G.~Myhre, J.~Nganga, R.~Prinn, G.~Raga,
%   M.~Schulz, and R.~V. Dorland, \enquote{Changes in atmospheric consituents and
%   in radiative forcing,} in \enquote{Climate Change 2007: The Physical Science
%   Basis. Contribution of Working Group 1 to the Fourth Assesment Report of
%   Intergovernmental Panel on Climate Change,}  S.~Solomon, D.~Qin, M.~Manning,
%   Z.~Chen, M.~Marquis, K.~B. Averyt, M.~Tignor, and H.~L. Miler, eds.
%   (Cambridge University Press, 2007).

% \end{thebibliography}

\end{document}